\documentclass[aps,prd,superscriptaddress,10pt]{revtex4-2}
\usepackage{color}
\usepackage{xcolor}
\usepackage{graphicx}
\makeatletter
\let\PrismOrigPackageWarning\PackageWarning
\def\PrismNamerefPkg{nameref}
\def\PackageWarning#1#2{%
  \def\PrismPkgName{#1}%
  \ifx\PrismPkgName\PrismNamerefPkg\else
    \PrismOrigPackageWarning{#1}{#2}%
  \fi
}
\usepackage{nameref}
\let\PackageWarning\PrismOrigPackageWarning
\makeatother
\usepackage[normalem]{ulem}
\usepackage{amsmath}
\usepackage{amssymb}
\usepackage{float}
\usepackage{comment}
\usepackage{slashed}
\usepackage{silence}

\definecolor{darkred}{rgb}{0.6,0,0}
\usepackage[colorlinks=true,linkcolor=darkred,citecolor=darkred,urlcolor=darkred, pdfborder={0 0 0}]{hyperref}
\usepackage{tikz}
\usepackage[compat=1.1.0]{tikz-feynman}
\tikzfeynmanset{warn luatex=false}

\usepackage{orcidlink}

\begin{document}

\title{Neutrino mass sum rules and the Alikhanov relation
}
\author{Davide Meloni~\orcidlink{0000-0001-7680-6957}}\email{davide.meloni@uniroma3.it }
\affiliation{Dipartimento di Matematica e Fisica, Universita` di Roma Tre, via della Vasca Navale 84, 00146 Rome, Italy}
\author{Stefano Morisi~\orcidlink{0000-0002-6474-8734}}\email{stefano.morisi@unina.it}
\affiliation{Dipartimento di Fisica ``Ettore Pancini'', Università degli studi di Napoli ``Federico II'', Complesso Univ. Monte S. Angelo, I-80126 Napoli, Italy}
\affiliation{INFN - Sezione di Napoli, Complesso Univ. Monte S. Angelo, I-80126 Napoli, Italy}
\author{Eduardo Peinado~\orcidlink{0000-0003-3803-3353}}\email{epeinado@fisica.unam.mx}
\affiliation{Instituto de Física, Universidad Nacional Autónoma de México
Ciudad de México, C.P. 04510, Mexico}

  \begin{abstract}
  The Alikhanov relation is consistent only with a squared neutrino mass sum rule that has never been studied in the literature. We study possible Dirac and Majorana mass textures that can reproduce such a squared relation. 
  Moreover, by studying a class of mass textures compatible with Alikhanov's relation, we find a lower limit for the lightest neutrino mass of the order of $10^{-4}$ eV for minimal model building assumptions.

  \end{abstract}
  \maketitle

  \section*{Introduction}

Recently, Alikhanov argued  \cite{Alikhanov:2026jmw} a phenomenological relation between the light neutrino squared mass differences
\begin{equation}\label{eq1}
R\,\equiv\,\frac{ \sqrt{\Delta m^2_{31}}+\sqrt{\Delta m^2_{21}} }{\sqrt{\Delta m^2_{31}}-\sqrt{\Delta m^2_{21}}} = \sqrt{2}.
\end{equation}
It is remarkable that the percentage variation of the parameter $R$ from $\sqrt{2}$,
by varying the atmospheric and solar square mass differences within $3\sigma$\,\cite{Capozzi:2025wyn}, 
is always below the $2\%$ level in both,
normal mass ordering (NO) and in the inverse one (IO). Namely, the {\it Alikhanov relation} is in good agreement with experimental data within $2\%$.

This relation has been already considered from the theoretical perspective \cite{Strumia:2026aod, Saad:2026ozw, Xing:2026dim}.

\vskip5.mm
Here we have found that equation\,(\ref{eq1}) gives the following relation between the absolute light neutrino masses, 
\begin{eqnarray}\label{rel0}
m_3^2&=&-(16+12\sqrt{2})\, m_1^2+(17+12\sqrt{2})\, m_2^2\qquad\mbox{NO} \,.\\
m_3^2&=&+(18+12\sqrt{2})\, m_1^2-(17+12\sqrt{2})\, m_2^2\qquad\mbox{IO} \,.
\end{eqnarray}
We note that this relation is numerically equivalent to the following mass relation
\begin{eqnarray}\label{rel1}
m_3^2&=&-\zeta \, m_1^2+(\zeta+1)\, m_2^2\qquad \mbox{with}\,\, \zeta\approx 33\qquad\mbox{NO} \,,\\
m_3^2&=&+\zeta \, m_1^2-(\zeta-1)\, m_2^2\qquad \mbox{with}\,\, \zeta\approx 35 \qquad\mbox{IO}\,.
\end{eqnarray}
We refer to such a mass relation as the {\it squared mass sum rule}.

In general, relations between light neutrino masses can be obtained in the framework of flavor symmetries models (typically based on discrete symmetries such as $A_4$, $S_4$, among others. For a review of flavor symmetry models see for instance \cite{King:2014nza}). Assuming Majorana neutrinos, these models predict  neutrino sum mass rules that can be classified as
\begin{equation}\label{smr}
m_3^{\xi} =  \lambda_1 m_1^{\xi}+\lambda_2 m_2^{\xi}\,,
\end{equation}
where $\lambda_i$ are in general complex constants that are model dependent and 
\begin{equation}\label{xi}
  \xi = -1,-1/2,+1/2,+1\,,  
\end{equation}
depending on the assumed neutrino mass {\it mechanism} in case of  Majorana neutrino. We note that\,(\ref{xi}) are the most studied cases, but it is also possible to obtain $\xi=\pm 1/n$ with $n>2$.  

For a review of most of the  mass sum rules studied in literature see, \cite{Dorame:2011eb} and \cite{King:2013psa}. These mass sum rules are very helpful because they can be used to discriminate between flavor symmetric models, giving constraints on the neutrino absolute mass scale and neutrinoless double beta parameter in case of Majorana neutrinos.

The relation\,(\ref{rel1})  is a special case of\,(\ref{smr}) with $\xi=2$ that has not been previously studied, mainly because it is difficult (if not impossible) to be obtained within the known 
mechanisms providing the Majorana neutrino masses.

Indeed in type-I seesaw mechanism case, denoting the  Dirac and Majorana mass matrices respectively as $M_D$ and $\mu$, the light neutrino $m_\nu$ matrix is given by
\begin{equation}\label{seesaw}
    m_\nu = -M_D\frac{1}{\mu}M_D^T\,.
\end{equation}
This is not the only possibility, neutrino masses can be generated for instance, linear, inverse, double or multiple seesaw. Therefore,  light neutrino masses can arises from multiple multiplication of $M_D$ and $\mu$ kind of matrices, where basically the (\ref{seesaw}) structure is repeated. So, in order to show our argument, we take the relation (\ref{seesaw}) as representative. We  have two possibilities from flavor models: i) the Dirac mass matrices have some predictive texture depending only on two parameters denoted as $a$ and $b$, while the Majorana one is proportional to the identity or ii) viceversa. 
In the first case the eigenvalues of $m_\nu$ are linear combination of $a^2$ and $b^2$ and therefore we obtain the case $\xi=+1/2$. In the second case we have that the eigenvalues of $m_\nu$ inversely proportional to linear combination of $a$ and $b$ corresponding to the case $\xi=-1$. The case $\xi=-1/2$ can be obtained from the inverse seesaw. While the case $\xi=+1$ comes either from dimension five operator
or inverse/linear low energy seesaw mechanisms. 

The case $\xi=+2$ requires that the square of the eigenvalues of $m_\nu$ are linear combination of two parameters. This case will be shown in the next section.

\section*{Origin of square mass sum rule}

As commented above, it is unknown how to obtain the mass relations given in eq.\,(\ref{rel1}). 
Actually, as far as we know, nobody has yet used this kind of mass relations.
Here we try, as examples, two neutrino mass textures that provides the square mass sum rule.

\subsection*{Dirac case}
We consider the $3\times 3$ non-symmetric mass matrix namely $M_D\ne M_D^T$ for the Dirac case, ${M_D}_{ij} \overline{\nu}_{Li}\,\nu_{R_j}+h.c.$\,
As an example let's consider the following mass matrix
\begin{equation}\label{eqM}
    M=\left(
    \begin{tabular}{ccc}
    $a+6 \,i \,b$&$-b$&0\\
    $b$&$a+6 \,i\, b$&0\\
    0&0&$a-29 \,i \,b$
    \end{tabular}
    \right)
\end{equation}
where $a,\,b$ are real arbitrary parameters.
In order to diagonalize this mass matrix we have to take the hermitian mass matrix $M\cdot M^\dagger$
that is
\begin{equation}
    M\cdot M^\dagger=\left(
    \begin{tabular}{ccc}
    $a^2+37\, b^2$&$12\,i\,b^2$&0\\
    $-12\,i\,b^2$&$a^2+37\, b^2$&0\\
    0&0&$a^2+841 b^2$
    \end{tabular}
    \right)\,,
\end{equation}
whose eigenvalues are
\begin{equation}\label{eig}
    m_1^2=a^2+25\, b^2,\quad m_2^2= a^2+49\, b^2,\quad m_3^2=a^2+841\, b^2\,,
\end{equation}
from which it follows the quadratic mass sum rule
\begin{equation}\label{eqour}
    m_3^2\,=\,34\, m_2^2- 33 \, m_1^2\,,
\end{equation}
that is exactly the relation\,(\ref{rel1}) that provides a 
good approximation of the Alikhanov's relation for the normal hierarchy case.

\vskip5.mm
We note that the mass matrix\,(\ref{eqM}) is just an example of a class of mass textures providing squared neutrino mass sum rules, indeed
\begin{equation}\label{eqM2}
    M_D=\left(
    \begin{tabular}{ccc}
    $a+i\, \alpha \,b$&$-\beta\, b$&0\\
    $\beta \, b$&$a+i\, \alpha \,b$&0\\
    0&0&$a-i\, h_3 \,b$
    \end{tabular}
    \right)=a\,\mathbb{I}_3+ i \,b \,H_D\,,\quad
    H_D=\left(
    \begin{tabular}{cc}
    $\alpha \mathbb{I}_2- \beta \sigma_2$&0\\
    0& $h_3 $
    \end{tabular}
    \right)
\end{equation}
where $\alpha,\beta,h_3$ are free parameter to be fixed. Our previous example\,(\ref{eqM}) correspond to $\alpha=6,\,\beta=1\,,h_3=29$. The matrix $H_D$ is  Hermitian with eigenvalues
\begin{equation}
    h_1=\alpha-\beta\,,\quad h_2=\alpha+\beta\,,\quad h_3 
\end{equation}
The diagonalization of\,(\ref{eqM2}) gives
\begin{equation}\label{eigg}
    m_1^2= a^2+h_1^2\,b^2\,,\quad
        m_2^2= a^2+h_2^2\,b^2\,,\quad
            m_3^2= a^2+h_3^2\,b^2\,,\quad
\end{equation}
so we need  $h_1< h_2< h_3$
and we obtain  the  relation
\begin{equation}
    m_3^2= \frac{h_3^2-h_2^2}{h_1^2-h_2^2} \,m_1^2+\frac{h_1^2-h_3^2}{h_1^2-h_2^2} \,m_2^2\,.
\end{equation}
If $(h_1,h_2,h_3)=(5,7,29)$ we get the mass sum rules of eq.\,(\ref{eqour}).

\subsection*{Majorana case}

Here we report an example of Majorana mass texture that provides the same squared mass sum rule.
\begin{equation}
M_{\rm Maj}=a\,\mathbb{I}_3+i\,b\,H_{\rm Maj}\,,\qquad
H_{\rm Maj}=\left(
    \begin{tabular}{cc}
    $\alpha \mathbb{I}_2+ \beta \sigma_1$&0\\
    0& $h_3 $
    \end{tabular}
    \right)\,.
\end{equation}
We note that since $M_{\rm Maj}=M_{\rm Maj}^T$ being $H_M$ real and symmetric, it is a Majorana like mass matrix with eigenvalues, assuming normal mass ordering,
\begin{equation}\label{eigM}
    m_1= a+i\,h_1\,b\,,\quad
        m_2= a+i\,h_2\,b\,,\quad
            m_3= a+i\,h_3\,b\,.\quad
\end{equation}
We note that compared to the Diac case, here $m_i$ are complex because of the presence of Majorana phases. So in this case we can build the linear relation between $m_i$
\begin{equation}
    m_3= \frac{h_3-h_2}{h_1-h_2} \,m_1+\frac{h_1-h_3}{h_1-h_2} \,m_2
\end{equation}
giving
\begin{equation}\label{eiggM}
    |m_1|^2= a^2+h_1^2\,b^2\,,\quad
        |m_2|^2= a^2+h_2^2\,b^2\,,\quad
            |m_3|^2= a^2+h_3^2\,b^2\,,\quad
\end{equation}
that is equivalent to the Dirac case.

Therefore 
the relation\,(\ref{eqour}) between $|m_i|^2$ can be obtained even in the case of pure Majorana neutrino. We highlight that the sum rules\,(\ref{smr}) are valid in general for complex eigenvalues $m_i$ while\,(\ref{eqour}) holds for $|m_i|^2$.
In the case $(h_1,\,h_2\,h_3)\,=\,(5,\,7,\,29)$ the linear mass sum rules is 
\begin{equation}\label{msrNO}
m_3\,=\,-11 \, m_1+12 \, m_2\,.
\end{equation}
For the inverted mass hierarchy, the values $(h_1,\,h_2\,h_3)\,=\,(137,\,139,\,1)$ produce the linear mass relation
\begin{equation}\label{msrIO}
m_3\,=\,69 \, m_1-68 \, m_2\,.
\end{equation}

\begin{figure}[h!]
\begin{center}
\includegraphics[scale=.8]{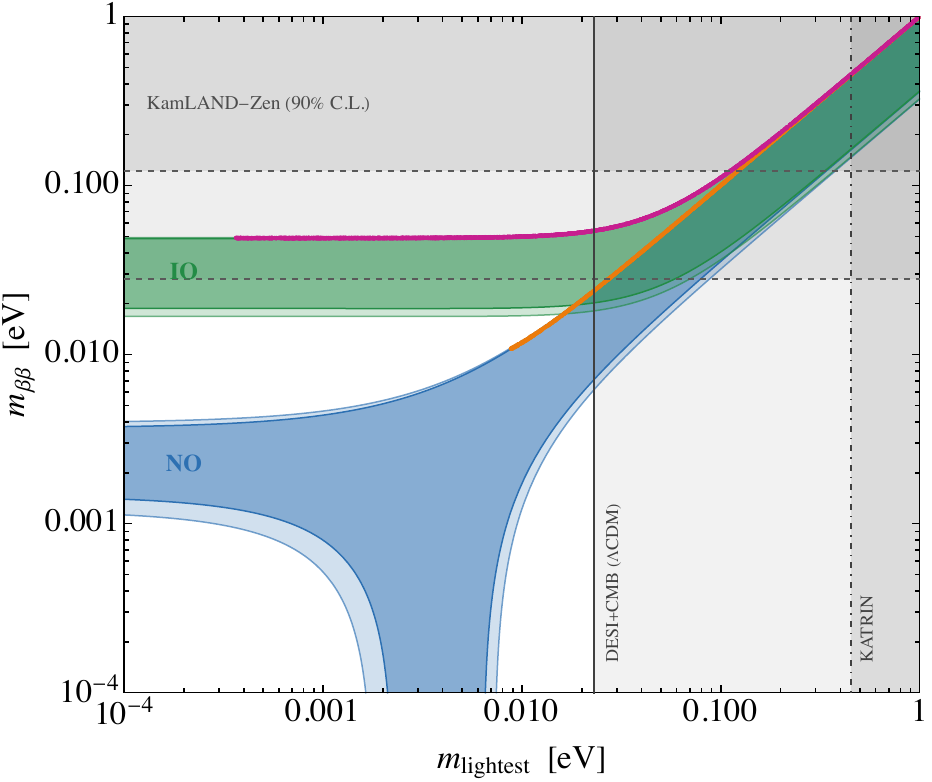}
\caption{\it Allowed regions for $m_{\beta\beta}$ as a function of the lightest neutrino mass for normal
(NO, blue) and inverted (IO, green) ordering. Dark bands (ight bands) oscillation parameters at their best fit ($3\sigma$ ranges) from the global fit~\cite{Capozzi:2025wyn}.
The orange and magenta curves are the NO and IO mass sum rules of the model. The horizontal grey band
is the KamLAND-Zen bound, $m_{\beta\beta}<28$--$122$~meV (90\% C.L.)~\cite{KamLAND-Zen:2024eml}. 
The solid vertical line is the cosmological bound from DESI DR2 BAO combined with CMB data in
$\Lambda$CDM, $m_{\rm lightest}<0.023$~eV (95\% C.L.)~\cite{Elbers:2025vlz} and the dash-dotted line
corresponds to the KATRIN bound $m_\beta<0.45$~eV (90\% C.L.)~\cite{KATRIN:2024cdt}.}\label{fig1}. 
\end{center}
\end{figure}

Compared to the Dirac case, in the Majorana one we can use the linear relation corresponding to the squared mass sum rule to constraint the neutrinoless double beta parameter $m_{\beta\beta}$ 
in terms of the lightest neutrino mass $m_1^{\rm min}$. The result is shown in figure\,(\ref{fig1}) where we report the normal\,(\ref{msrNO}) and inverse\,(\ref{msrIO}) cases.

\section*{Pell's equation}
On the other hand we can look for the most general  set of integer parameters $(h_1,h_2,h_3)$ that reproduce the squared mass sum rules related to 
the Alikhanov relation. 
By replacing the eigenvalues\,(\ref{eigg}) into the relation\,(\ref{eqour}) we have
\begin{equation}\label{genpell}
h_3^2-34\,h_2^2\,=\,-33\,h_1^2\,,
\end{equation}
that, for a fixed value of $h_1$, 

is a generalized Pell's equation\,\cite{Pell}, $x^2-D\,y^2=N$, with $D=34$, $N=-33\,h_1^2$, $x=h_3$ and $y=h_2$. 
The associated Pell's equation $x^2-34\,y^2=1$ has the fundamental solution $(x,y)=(35,6)$, which generates transformations mapping solutions of (\ref{genpell}) into solutions of (\ref{genpell}). Given a solution ($h_3$, $h_2$) of (\ref{genpell}), a new solution with the same $h_1$ is obtained as
\begin{equation}\label{pellrecursion}
(h_3,h_2)\;\to\;\big(\,|35\,h_3\pm 204\,h_2|\,,\;|35\,h_2\pm 6\,h_3|\,\big)\,,
\end{equation}
and, by iterating the upper sign, one gets an infinite set of integer solutions. 
For instance, starting from $(h_1,h_2,h_3)=(5,7,29)$ the upper sign gives $(5,419,2443)$ and the lower sign gives $(5,71,413)$. 

Moreover eq.\,(\ref{genpell}) always has the trivial solution $h_2=h_3=h_1$ 
which is degenerate but, once inserted in\,(\ref{pellrecursion}), generates the triples $h_1\,\cdot (1,29,169)$ and $h_1\,\cdot(1,41,239)$. 
For a given $h_1$ the solutions of\,(\ref{genpell}) are grouped in a finite number of classes, each one generated from a fundamental solution through\,(\ref{pellrecursion}). 
For $h_1=5$, for instance, the triple $(5,19,107)$ belongs to a different class from $(5,7,29)$, and gives $(5,23,131)$ with the lower sign in\,(\ref{pellrecursion}), which belongs to the same class. 

The integer solutions of\,(\ref{genpell}) with $0<h_1<h_2<h_3$ are bounded from below: a direct search shows that there are none with $h_3<29$, so that
\begin{equation}\label{h3min}
  h_3  \ge 29\,,
\end{equation}
the minimal solution being $(h_1,h_2,h_3)=(5,7,29)$.

\section*{Minimum of the lightest neutrino mass}

From eq. (\ref{eigg}) the solar squared mass difference give us
\begin{equation}
b=\sqrt{\frac{\Delta m_{21}^2}{h_2^2-h_1^2}}\,,
\end{equation}
and the lightest neutrino mass $m_1^2=a^2+h_1^2\, b^2$ takes its minimum value when $a=0$, that is 
\begin{equation}\label{lowerm1}
m_1^{\rm min}=\sqrt{h_1^2 b^2}=\sqrt{\frac{h_1^2 }{h_2^2-h_1^2}\Delta m_{21}^2}\,.
\end{equation}

Different sets $(h_1,h_2,h_3)$ correspond to different choices  of the parameters $\alpha$ and $\beta$ in eq.\,(\ref{eqM2}) and so to different models.
By varying $(h_1,h_2,h_3)$ we can found the corresponding  minimal value of $m_1^{\rm min}$, see table\,(\ref{tab:placeholder}).
Since the lower limit\,(\ref{lowerm1}) depends only on $h_1/h_2$, it decreases when $h_1/h_2\to 0$, which happens only for large $\alpha$ and $\beta$. 
Requiring $\alpha$ up to $\mathcal{O}(10)$ (larger values being difficult to justify in a concrete flavor model) one obtains $m_1\gtrsim 10^{-4}\,\mathrm{eV}$, see Table\,(\ref{tab:placeholder}) for specific numerical examples.

We note that for smallest biggest $h_3$ number of the set case $(h_1,h_2,h_3)=(5,7,29)$ of normal mass ordering, the lightest neutrino mass has a minimum at about $0.008$ eV.

\begin{table}[h!]
    \centering
    \begin{tabular}{l|c|c|c}
    \hline
        $(h_1,h_2,h_3)$ & $\alpha$ & $\beta$ & $m_1^{\rm min}$(eV)  \\
        \hline
        \hline
       $(5,7,29)$ & $6$ & $1$ & $0.00883$  \\
       $(3,7,37)$ & $5$ & $2$ & $0.00411$  \\
       $(5,19,107)$ & $12$ & $7$ & $0.00236$  \\
       $(1,29,169)$ & $15$ & $14$ & $0.00030$  \\
       \hline
    \end{tabular}
    \caption{\it Predicted value of the lightest neutrino mass for different choices of the Pell parameters in the normal ordering hierarchy.}
    \label{tab:placeholder}
\end{table}

\section*{Conclusions}
Alikhanov has recently proposed a simple relation 
between the two neutrino square mass differences: the ratio of the sum to the difference of their square roots 
equals $\sqrt{2}$. This relation is in agreement with experimental data at the $2\%$-level.

We observed that Alikhanov's relation implies a square neutrino mass sum rules. Relations among neutrino masses have been widely studied in literature but, to our knowledge, never in the squared form.  
In this work we propose two mass textures, 
respectively for Dirac and Majorana cases, that 
give exactly the Alikhanov's relation.
In particular we studied class of textures that are related to each other by orbits of the Pell's equation.

The stronger prediction arising from the proposed classes of textures is the presence of a  lower limit for the lightest neutrino mass of the order of $10^{-3}$\,eV by requiring reasonable Yukawa coupling. The simplest example found has Pell's numbers $(h_1,h_2,h_3)=(5,7,29)$ and the corresponding lightest neutrino mass is $8\cdot 10^{-3}$\,eV  for the normal neutrino mass ordering.
In the case of Majorana neutrinos,  we have studied the implication for the neutrinoless double beta decay, { showing that, for normal ordering, the sum-rule prediction for $m_{\beta\beta}$ is a  line that starts at $m_{\rm lightest}\simeq 9\times10^{-3}$\,eV, with $m_{\beta\beta}\gtrsim 10^{-2}$\,eV. For inverted ordering the prediction lies at the top of the band, $m_{\beta\beta}\simeq 5\times10^{-2}$\,eV, down to $m_{\rm lightest}\simeq 4\times10^{-4}$\,eV. Both predictions}.
 are not very far from the 
future experimental sensitivity. 

\section*{Acknowledgements}
This work was supported by DGAPA UNAM Grant No. PAPIIT-IN111625.

\end{document}